\documentclass[twocolumn ]{aastex7}
\usepackage[T1]{fontenc} 
\usepackage[utf8]{inputenc} 
\usepackage{amsmath}

\newcommand\earthmass{$M_{\oplus}$}

\newcommand\solmass{$M_{\odot}$}

\newcommand{\ain}{a_{\rm in}}
\newcommand{\aout}{a_{\rm out}}
\newcommand{\abound}{a_{\rm bound}}
\newcommand{\atarg}{a_{\rm targ}}
\newcommand{\atclo}{a_{\rm tc,lo}}
\newcommand{\atchi}{a_{\rm tc,hi}}
\newcommand{\atran}{a_{\rm tran}}
\newcommand{\ftarg}{F_{\rm targ}}
\newcommand{\fcol}{F_{\rm col}}
\newcommand{\fej}{F_{\rm ej}}
\newcommand{\jtclo}{j_{\rm tc,lo}}
\newcommand{\jtchi}{j_{\rm tc,hi}}
\newcommand{\msmall}{M_{\rm small}}
\newcommand{\mout}{M_{\rm out}}
\newcommand{\mstar}{M_\ast}
\newcommand{\mtarg}{M_{\rm targ}}

\newcommand{\mearth}{M_\oplus}

\newcommand{\pcol}{P_{\rm col}}
\newcommand{\pej}{P_{\rm ej}}
\newcommand{\prip}{P_{\rm rip}}
\newcommand{\rout}{R_{\rm out}}
\newcommand{\tbar}{t_{\rm bar}}
\newcommand{\vesc}{v_{\rm esc}}
\newcommand{\vrel}{v_{\rm rel}}
\newcommand{\vkep}{v_{\rm kep}}

\begin{document}

\title{Evidence that Comet Delivery in Compact Planetary Systems Is Stellar-Mass Independent}

\author[0000-0001-9046-2265]{John Chambers}
\affil{Earth and Planets Laboratory, Carnegie Institution for Science, 5241 Broad Branch Road, NW, Washington, DC 20015, USA}
\email[show]{jchambers@carnegiescience.edu}  

\author[0000-0001-8401-4300]{Shubham Kanodia}
\affil{Earth and Planets Laboratory, Carnegie Institution for Science, 5241 Broad Branch Road, NW, Washington, DC 20015, USA}\email{skanodia@carnegiescience.edu}

\begin{abstract}
Understanding the delivery of volatiles to exoplanets from outer system reservoirs remains critical for assessing habitability. We present a general Markov chain framework that models the dynamical delivery of comets from exo-Kuiper belts to inner planetary systems as a function of stellar mass and planetary system architecture. Our model treats cometary orbital evolution as a diffusion process driven by gravitational scattering from planets, accounting for collision and ejection probabilities along each orbital pathway. Comparing against N-body integrations, we find order-of-magnitude agreement across a range of planetary configurations. We apply this framework to systems spanning 0.1 -- 1 \solmass{} and find that the efficiency of cometary delivery is primarily determined by system compactness rather than stellar mass alone. Such compact systems may be expected around M-dwarfs when accounting for scaling with stellar luminosity. Additionally the presence of giant planets aids ejection rather than inward scatter. When applied to specific systems including the Solar System, TRAPPIST-1, and Kepler architectures, our results indicate that if system orbital separations scale with stellar properties (consistent with observations), then the fractional delivery of cometary volatiles becomes largely independent of host star mass, though we note the importance of also considering the delivery timescales relative to the pre-main sequence stellar lifetimes when estimating volatile budgets. This has important implications for understanding water delivery to potentially habitable planets around the most common stars in our Galaxy, as well as for contextualizing observations with JWST and upcoming surveys targeting terrestrial planets around M-dwarfs. 
\end{abstract}


%
%
\section{Introduction} 

Understanding the origin of volatiles (specifically water) on Earth has been a long-standing mystery \citep[e.g.,][]{morbidelli_2000, porcelli_2003, alexander_2018, obrien_2018, meech_2020}. The deuterium to hydrogen (D/H) ratios of different reservoirs are the primary indicators (along with some noble gas isotopes) used to constrain the origin of volatiles \citep{eberhardt_1995, balsiger_1995, robert_2001}. It is largely expected that Earth formed in the inner Solar system \citep{wetherill_1980, chambers_1998, chambers_2001}. Some of the hypotheses typically invoked to explain Earth's water content include (i) in-situ accretion of water \citep[][]{hallis_2015, kral_2024} though this is expected to contribute a small fraction to the water budget since the inner Solar system and particularly differentiated planetesimals, are expected to have been quite dry \citep{abe_2000, newcombe_2023}. (ii) water formed by the interaction of the primordial magma ocean with nebular hydrogen gas, though this is difficult to reconcile with volatile isotope ratios  \citep{ikoma_2006, young_2023}. (iii) dynamic delivery from outer Solar system beyond the snow-line. The last of these is typically sub-divided into delivery from water-rich asteroids\footnote{Though \citet{piani_2020} argue that the water was supplied by enstatite chondrite-like building blocks from the inner Solar system.} \citep{morbidelli_2000, alexander_2012, sarafian_2014, piani_2023} and icy comets\footnote{Though recent studies have suggested that the D/H ratio in icy comets might be incompatible with terrestrial water \citep{altwegg_2015, paquette_2021}.} \citep{chyba_1987, owen_1995}.

The dynamical delivery of water to Earth from the outer Solar system comets is expected to have been gravitationally influenced by the presence of outer gas giant planets \citep{wetherill_1994, lunine_2001, levison_2001, walsh_2011, nesvorny_2024}. These water delivery studies for the Solar system have since been expanded to extra-solar planetary systems around Solar-type stars to investigate the impact of analogous cold Jupiters on their system habitable-zones \citep[e.g.,][]{raymond_2006, quintana_2014, childs_2019}.

Outside the Solar system, there is a rising body of evidence for cometary reservoirs in exoplanetary systems through debris disks, which are assumed to be replenished through planetesimal collisions analogous to the Kuiper belt \citep{wyatt_2008, hughes_2018}. Transient absorption features have also been detected in photometric surveys and attributed to star-grazing exocomets, such as the ones in $\beta$-Pictoris \citep{kiefer_2014} and now in additional systems \citep{rappaport_2018, zieba_2019, kiefer_2023}. However these detections have mostly been around Solar-type or more massive stars.

Conversely, the small and red M-dwarfs, which form the majority of the stars in the Galaxy \citep{henry_1994, reyle_2021} range in mass from $\sim$ 0.08 -- 0.60 \solmass, and effective temperatures,  2700 -- 4000 K. However, coupled with their extended pre main-sequence lifetimes \citep{adams_2004} and high-energy radiation environments \citep{pettersen_1989, hawley_2000, france_2018} typically result in very different outcomes of planet formation and evolution to Solar-type stars. Unsurprisingly, formation and population synthesis studies find that the in-situ accretion of water by rocky planets in M-dwarf systems is dependent on the disk lifetimes, thermal evolution, and migration histories \citep{lissauer_2007, mulders_2015, tian_2015, alibert_2017, kimura_2022}, though on average M-dwarf rocky planets are expected to be water-deficient \citep{lissauer_2007, luger_2015, lobo_2023, chen_2025}. 

Interestingly, \cite{clement_2022} find that dynamical perturbations of asteroids in outer exoplanetary systems (beyond the ice-line) could be a plausible source of substantial volatile delivery for such systems subject to the presence of Neptunes or Jovians. Additionally, \cite{wyatt_2017} compare the effect of stellar mass between the Sun and TRAPPIST-1 for cometary influx \citep{gillon_2017} using $N$-body simulations. \citet{kral_2018} compare the effect of different delivery mechanisms (planet scattering, Kozai-Lidov, Galactic tides) on the inward scattering of comets for the TRAPPIST-1 system. However existing $N$-body studies sample a limited parameter space of planetary architectures and initial conditions since they can be computationally expensive to run.  Thus it has not been possible to robustly determine which are primary parameters driving these differences. \textit{Is it the lower stellar mass, or the smaller system sizes? Or could it be the difference in planetary architecture between TRAPPIST-1 and the Solar system? }

 Thus, in this manuscript we develop a general framework that models the dependence of volatile delivery from exo-Kuiper belts \citep[such as ][]{lebreton_2012} to the inner stellar system as a function of stellar mass as well as the  presence of outer planets (their mass and location). This is focussed on mature planetary systems where the gas disks have dissipated away.  Given the number of potential factors that can influence this process such as the comet mass reservoir, location of exo-Kuiper belt, outer system planetary architecture that shepherds comets to the inner system, etc., we make a series of assumptions that are justified in Section 2 to enable predictions regarding the stellar mass dependence for exo-cometary pollution influencing present-day exoplanetary atmospheres. This is particularly relevant for contextualizing JWST observations of systems like TRAPPIST-1 \citep{gillon_2013} orbiting ultracool stars, as well as surveys of small planets around M-dwarf stars such as the Hot Rocks Survey \citep[JWST GO 3730;][]{august_2025}, the Rocky Worlds DDT \citep{redfield_2024} and potentially giant planets around M-dwarf stars \citep[JWST GO 3171;][]{kanodia_2023}. In Section 3 we discuss the application of this model to quantify the delivery of comets to the habitable zones of planetary systems across a range of parameter spaces, in addition to applying it to specific planetary systems in Section 4.  We discuss our findings and conclude in Section 5.

%
%
\section{Methods}
\label{sec:methods}

In this and the following sections, we describe a simple model for the delivery of comets to a target planet orbiting close to a single star. We assume that the comets originate from a narrow belt analogous to the Kuiper belt in the Solar System. The belt lies just beyond the outermost planet in the system.

Interior to the comet belt there are multiple planets, one of which is the target planet. In order to keep the model general, we do not specify the number of planets or their individual orbits, except for the target body. However, we assume that the planets are closely packed, which seems to be a common aspect of multi-planet exosystems \citep{raymond_2009}. We also assume that the planetary orbits are roughly circular and coplanar.

The typical architecture of extrasolar planetary systems is still unclear, given that we lack good constraints on the frequency and distribution of planets orbiting more than a few AU from their star \citep{lagrange_2023}. Here, we assume a typical system architecture akin to the Solar System, with small planets in the inner system and giant planets in the outer system. The boundary between these subsystems is a model parameter, and we allow for cases in which one of these subsystems is absent. 

In exosystems containing multiple small planets, these planets often have similar masses \citep{weiss_2018}, so we assume that the small planets in the model have uniform masses. We allow for non-uniform giant planets in the outer system, and assume the masses of the giants follow a power law as a function of distance.

We assume that, in a first approximation, the dynamical evolution of a comet can be described by its orbital semi-major axis $a$. To keep the model simple and one-dimensional, we do not track the eccentricity $e$ and inclination $i$ of a comet explicitly. Cometary orbits are assumed to be moderately eccentric and inclined when their orbit lies within the planetary system. For comets perturbed beyond the outermost planet, we continue to track their semi-major axis, but assume they maintain a periastron close to the outermost planet. These orbits become highly eccentric when $a$ is large.

At any point in time, the dynamical evolution of a comet is assumed to be controlled by a planet with semi-major axis $a_p$ equal to that of the comet. The mass of this planet is calculated based on $a$, as described above. There are 2 exceptions: (i) when $a$ is greater than the orbit of the outermost planet, the comet's evolution is controlled by \textit{that} planet; and (ii) when $a$ is close to the orbit of the target planet, the comet's evolution is determined by the target planet. 

In addition to a comet's orbital evolution, we also consider collisions with a planet and ejections due to a close encounter. Only collisions and ejections with the controlling planet are considered.

\textit{The model is intended to provide an initial, order-of-magnitude assessment of the efficiency of delivery of cometary material to an inner planet, and the mean lifetime of these comets.} The model can be applied to a large number of systems very quickly (few seconds). Unlike other methods, it can be applied when only the approximate architecture of the planetary system is known. It can also determine very low collision probabilities without having to simulate a very large number of individual orbits. Once potentially interesting cases have been identified, these can be examined more rigorously using the \"Opik-Arnold scheme \citep{arnold_1965, wetherill_1974, huang_2026} or $N$-body integrations.

\subsection{Limitations}

We note some limitations of the model. Firstly, it does not explicitly consider the planetary orbital spacing in a system. We assume closely packed multi-planet systems. The results of the $N$-body simulations by \cite{marino_2018} in the next section, suggest spacing does not play a large role in practice. 

We also assume that the orbits of the planets are circular and coplanar. Our scheme does not track the evolution of a comet's orbital eccentricity $e$ and inclination $i$. Instead, it adopts typical values for planet-crossing asteroids. As we will see below, the values of $e$ and $i$ are mainly relevant when calculating the probability of collision or ejection due to a close encounter with a planet. Provided that planetary eccentricities and inclinations are typically smaller than those of the comets, the same scheme can be used if we specify that $e$ and $i$ represent the typical combined eccentricity and inclination of a comet with respect to a planet.

A \textit{potentially} serious drawback is that the scheme doesn't include the effects of orbital resonances or dynamical evolution of planets. Resonances can play a significant role in the dynamics of small bodies in certain circumstances such as the evolution of bodies in the main asteroid belt of the Solar System.  Similarly the dynamical evolution of planets could change their inclination and add eccentricity to their orbits, which would cause changes in their instantaneous locations. More generally we assume that the orbits of the planets are static. While this is not true for Solar system formation models that invoke migration of the outer giant planets \citep{tsiganis_2005, walsh_2011, raymond_2014}, it is largely valid for more mature planetary systems after the initial phase of planet migration.

In common with many numerical studies, our scheme doesn't include cometary evolution due to non-dynamical effects such as evaporation and break up caused by stellar insolation. Comets that cross into inner systems are heated by the stellar insolation and lose volatiles progressively, so the mass reaching the target planet is not compositionally identical to the mass leaving the belt. This effect is architecture dependent, and in principle could be accounted for by coupling a sublimation prescription to our Markov-chain model,  which we defer to future work.

Finally, though not a limitation of this model, its general applicability can be limited by our observational constraints on exo-Kuiper belts as well as outer planetary systems. For example, the occurrence of debris disks around M-dwarfs is poorly constrained \citep{lestrade_2006, lestrade_2025}, as is their size and mass distribution. Similarly, radial velocity surveys are starting to attain the baselines required to detect Solar system-like Jupiters \citep{mayor_2011, fulton_2021} but still have poor occurrence rate constraints beyond $\sim$ 5 AU.

\subsection{Framework}

We model the evolution of a comet's orbit as a diffusion in its semi-major axis $a$ caused by planetary perturbations. Following \cite{tremaine_1993, brasser_2008}, the root mean squared change in $a$ per orbit, due to distant planetary encounters, is roughly given by

\begin{equation}
\langle ( \Delta a )^2 \rangle^{1/2}
\simeq \frac{10 a^2 M_p}{a_p \mstar}
\label{eq-deltaa}
\end{equation}
where $M_p$ and $a_p$ are the mass and semi-major axis of the planet, and $\mstar$ is the stellar mass.

At any point in time, we assume that the controlling planet has a semi-major axis comparable to $a$ or the distance of the outermost planet, whichever is smaller. Thus
\begin{eqnarray}
\langle (\Delta a)^2 \rangle^{1/2} &\simeq&
\frac{10 a M_p}{\mstar}
\hspace{23mm} a < \aout \nonumber \\
&\simeq&\frac{10 a^2 \mout}{\aout \mstar}
\hspace{19mm} a > \aout
\end{eqnarray}
where $\mout$ and $\aout$ are the mass and semi-major axis of the outermost planet.

\subsubsection{Collision Probability with a Planet}
The collision cross section $\sigma$ between a comet with semi-major axis $a$ and eccentricity $e$, and a planet with mass $M_p$, radius $R_p$, and a circular orbit with semi-major axis $a_p$ is
\begin{equation}
\sigma = \pi R_p^2 \left[ 1 + \frac{\vesc^2}{\vrel^2} \right]
= \pi R_p^2 \left[ 1 + \frac{2M_p a_p}{\mstar R_p e^2} \right]
\end{equation}
where $\vesc$ is the escape velocity from the planet, and $\vrel$ is the typical relative velocity between the comet and the planet, given by
\begin{equation}
\vrel \sim e \left( \frac{G\mstar}{a_p} \right)^{1/2}
\end{equation}
Note that we do not track the eccentricity evolution. Instead we calculate $\vrel$ by adopting a value of $e=0.5$, which is typical for planet-crossing Centaur asteroids in the Solar System.

The collision probability per orbit of the comet is
\begin{equation}
\pcol = 2 \times \frac{\sigma}{A} \sim 
\frac{R_p^2}{a_p^2 e}  
\left[ 1 + \frac{2M_p a_p}{\mstar R_p e^2} \right]
\label{eq-pcol}
\end{equation}
where the factor of 2 accounts for the inward and outward legs of the cometary orbit. Here, $A$ is the regional area that could contain the planet when the comet crosses the planet's orbit, given by
\begin{equation}
A \sim 2 \pi a_p \times 2i a_p
\end{equation}
where $i$ is the inclination of the comet's orbit, and we have assumed that $i \sim e/2$.

Considering all values of $a$, we get
\begin{eqnarray}
\pcol &\sim& 
\frac{R_P^2}{a^2 e}  
\left[ 1 + \frac{2M_p a}{\mstar R_p e^2} \right]
\hspace{18mm} a < \aout \nonumber \\
&\sim & 
\frac{\rout^2}{\aout^2 e}  
\left[ 1 + \frac{2\mout \aout}{\mstar \rout e^2} \right]
\hspace{12mm} a > \aout
\end{eqnarray}

\subsubsection{Ejection Probability}
If a comet encounters a planet with mass $M_p$ at an impact parameter $b$, the change in orbital velocity $v$ is roughly
\begin{equation}
\Delta v \sim \frac{GM_p}{b \vrel}
\end{equation}
The specific orbital energy of the comet is
\begin{equation}
E = \frac{v^2}{2} - \frac{G\mstar}{r} = -\frac{G\mstar}{2a}
\end{equation}
so that
\begin{equation}
\Delta E = \frac{G\mstar}{2a^2} \Delta a
\sim \left( \frac{G\mstar}{a_p} \right)^{1/2} \Delta v 
\end{equation}
Ejection during a single encounter requires that $\Delta a \sim a$, so the maximum impact parameter for ejection is
\begin{equation}
b \sim \frac{GM_p}{\vrel \Delta v}
\sim
\frac{2a M_p}{e\mstar}
\end{equation}
The ejection probability per orbit of the comet is
\begin{equation}
\pej = 2 \times \frac{\pi b^2}{A}
\end{equation}
where $A$ has the same meaning as the previous section. 

In general, we have
\begin{eqnarray}
\pej &\sim& \frac{4 M_p^2}{e^3 \mstar^2}
\hspace{25mm} a < \aout \nonumber \\
&\sim & \frac{4\mout^2 a^2}{e^3 \mstar^2 \aout^2}
\hspace{19mm} a > \aout
\label{eq-pej}
\end{eqnarray}

As noted earlier, we adopt $e=0.5$ in the simulations because this is a typical value for planet-crossing Centaur asteroids. Strictly speaking, the diffusion scheme given by Eqn.~\ref{eq-deltaa} is most appropriate for very eccentric orbits ($e\sim 1$), so the ejection rate given by Eqn.~\ref{eq-pej} might be an overestimate by as much as a factor of 8, given the $1/e^3$ dependence. However, we note that our treatment of ejections is only approximate for large values of the eccentricity. We argue that the dependence on mass and orbital distance in Eqn.~\ref{eq-pej} is more important than the precise value of $e$ that is used.

\subsubsection{Considering both Collisions and Ejections}
Whether a comet is lost due to a collision or ejection depends on how closely it approaches a planet. Some encounter distances satisfy the conditions for both collision and ejection. In such cases, we always assume the outcome is a collision. We modify the ejection probability as follows
\begin{eqnarray}
\prip &=& \max[ \pcol, \pej]
\nonumber \\
\pej &\rightarrow& \prip - \pcol
\label{eq-prip}
\end{eqnarray}
where $\prip$ is the combined probability of removal by a planet due to collisions and ejections. In this framework, some planets may be unable to eject any comets because the necessary encounter distances result in a collision instead.

\subsubsection{Planetary Masses}
As discussed earlier, we assign uniform masses to planets in the inner part of the system, and masses that are a power law function of distance to bodies in the outer part of the system. Specifically, we have
\begin{eqnarray}
M_p &=& \msmall \hspace{27mm} a_p < \atran
\nonumber \\
&=& \mout \left( \frac{a_p}{\aout} \right)^c
\hspace{15mm} a_p > \atran
\end{eqnarray}
where $c$ is a constant parameter, and $\atran$ is the distance at which the planets transition from small, inner planets to giant, outer planets. Note that the planetary masses are not necessarily continuous at $\atran$.

If no giant planets are present, we set $\mout$ equal to $\msmall$. If no small planets are present, we set $\atran$ equal to $\atchi$, which is defined in the next section.

\begin{figure}
    \centering
    \includegraphics[width=1.05\linewidth]{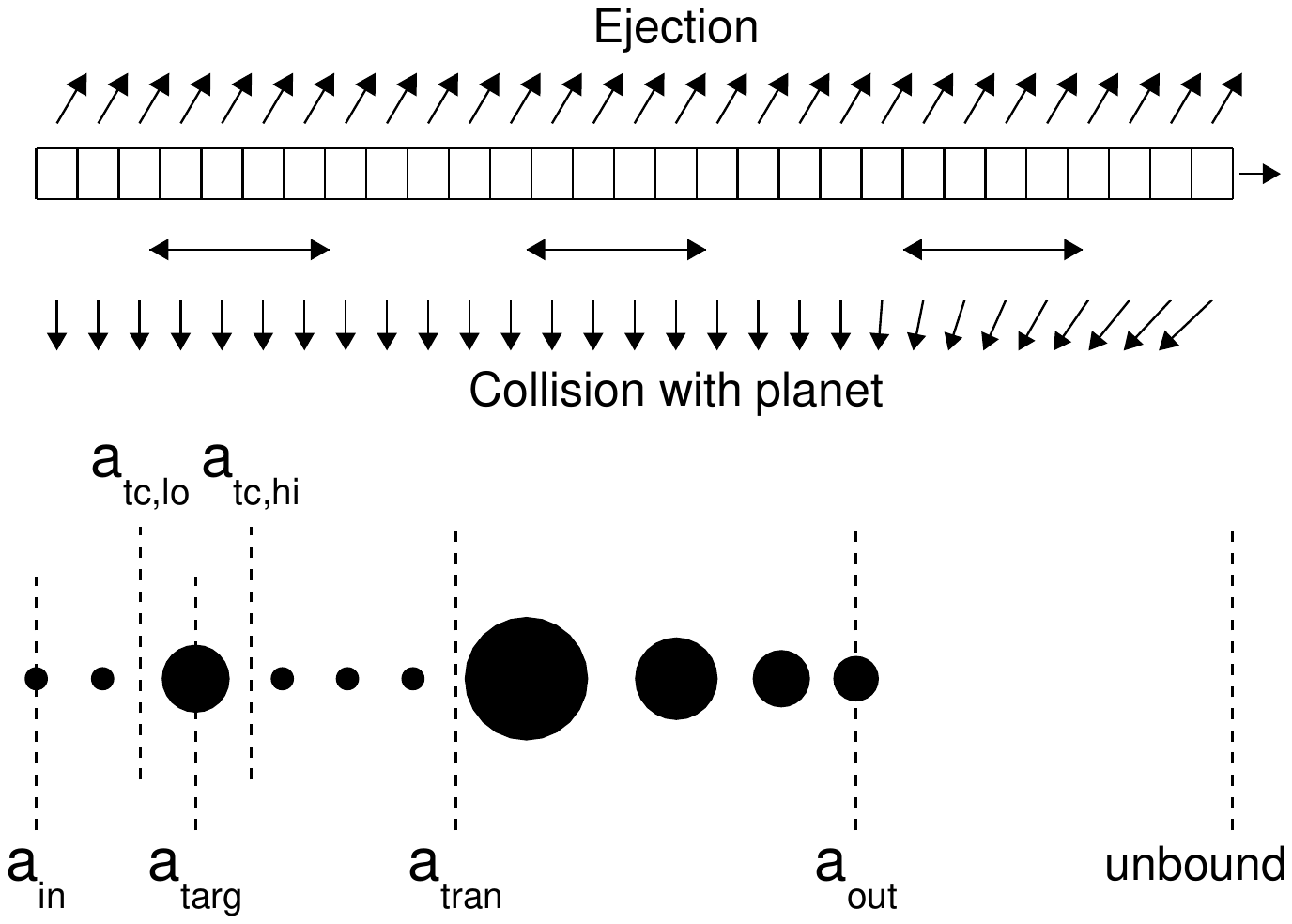}
    \caption{Schematic of the Markov chain model for the delivery of comets to a planet located close to a single star. The square boxes in the figure represent different orbital distances for a comet. The horizontal arrows represent transitions between these boxes (changes in the orbit) due to weak planetary perturbations. The other arrows indicate removal of comets by collisions with a planet or ejection following a close encounter with a planet. The different variables used are defined in \autoref{table-variables}.}
    \label{fig:MarkovSchematic}
\end{figure}

A schematic of the planetary masses and important distances is shown in \autoref{fig:MarkovSchematic}. 

\subsubsection{Markov Chain Model}
To proceed further, we change to a new distance variable $y$, which is defined as a piecewise function of $a$ in Equation \ref{eq:y}, where $\mtarg$ is the mass of the target planet, and $\atclo < a < \atchi$ is the region that is dynamically controlled by the target planet.

\begin{align}\label{eq:y} 
y(a) &= y(\atclo) + \frac{\mout}{\msmall} 
\ln \left( \frac{a}{\atclo} \right) \nonumber
\hspace{8mm} a < \atclo
\\
&= y(\atchi) 
+ \frac{\mout}{\mtarg} \ln \left( \frac{a}{\atchi} \right)
\hspace{8mm} \atclo < a < \atchi \nonumber
\\
&= y(\atran) 
+ \frac{\mout}{\msmall} \ln \left( \frac{a}{\atran} \right)
\hspace{7mm} \atchi < a < \atran \nonumber
\\
&= \ln \left( \frac{a}{\aout} \right)
\hspace{35mm} \atran < a < \aout,\ c = 0 \nonumber
\\
&= \frac{1}{c} \left[ 1 - \left(\frac{\aout}{a} \right)^c \right]
\hspace{25mm} \atran < a < \aout,\ c \neq 0 \nonumber
\\
&= 1 - \frac{\aout}{a} \hspace{38mm} \aout < a < \abound
\end{align}

In general, the size of the region controlled by the target planet will depend on the masses and orbital spacing of the planets. Here we assume this region is bounded by
\begin{eqnarray}
\atclo &=& \atarg - n_{\rm rh} R_H
\nonumber \\
\atchi &=& \atarg + n_{\rm rh} R_H
\end{eqnarray}
where $R_H$ is the Hill radius of the target planet, given by
\begin{equation}
R_H = \atarg \left( \frac{\mtarg}{3 \mstar} \right)^{1/3}
\end{equation}
and $n_{\rm rh}$ is a model parameter that determines the half-width of the region controlled by the target planet in terms of its Hill radius.

We note that the gravitational reach of the target planet and the average planetary spacing in real systems are both likely to scale with the Hill radius, so these expressions seem reasonable. Here, we adopt $n_{\rm rh} = 5$ based on the typical spacing observed in tightly packed multi-planet exosystems \citep{millholland_2021}

Comets with semi-major axes larger than $\abound$ are assumed to become unbound from the star, and are removed. Typically, we use $\abound = 5\times 10^4$ AU, which is comparable to the outer edge of the Oort cloud \citep{duncan_1987}.

In terms of the new distance variable $y$, the root-mean-squared change per orbit of a comet is the same for each semi-major axis range in Eqs.~\ref{eq:y}, and is
\begin{equation}
(\Delta y)_{\rm rms} = \langle ( \Delta y )^2 \rangle^{1/2} = \frac{10\mout}{\mstar}
\end{equation}
which is independent of $y$. 

We model the orbital evolution of a comet as a random walk in $y$ with fixed step size $(\Delta y)_{\rm rms}$. Each step corresponds to one orbit of the comet, with equal probability of moving to larger or smaller $y$. At every step, there is also a chance that the comet will collide with a planet or be ejected, calculated using $\pcol$ and $\pej$ given earlier.

This scheme can be described using a Markov chain \citep{esposito_1978} in which comets move along a 1D grid of discrete states \footnote{Some previous works have used Markov chains on a 2D grid of perihelion and aphelion distances to calculate the evolution of short-period comets and Kuiper-belt objects within the specific architecture of the Solar System \citep{rickman_1979, levison_1991}}. Four extra states are added, corresponding to particular end states for the comet. The first of these corresponds to a collision with the target planet. The second state represents a comet that reaches the outer edge of the grid, where it becomes unbound. The third and fourth states represent collisions with another planet, and ejections due to a close encounter with any planet, respectively. These 4 states are all {\em absorbing\/} or sink  states---a comet becomes trapped if it enters one of these states. 

There are also $n$ {\em non-absorbing\/} states corresponding to different orbital distances for the comet. A comet in one of these states can move to a neighboring state or an absorbing state. The $y$ value of non-absorbing state $j$ is given by
\begin{equation}
y_j = y(\ain) + j \Delta y
\label{eq-yj}
\end{equation}
All comets are assumed to originate just outside the outermost planet, with $y(\aout) = 0$. We set the inner edge of the grid to be $y(\ain)$ where $\ain$ is the distance of the innermost planet. Comets that are perturbed inwards from $\ain$ are likely to maintain apoapse close to the innermost planet, so that $a$ will not decrease much. Thus, we assume that comets that would take an inward step from this state actually remain in this state. (An implicit assumption is that collisions with the star are a negligible end state, which is plausible unless resonances are involved.) 

\begin{table}[]
    \centering
    \begin{tabular}{l|c}
         Parameter & Symbol \\
         \hline
         Semi-major axis of innermost planet & $\ain$ \\
         Semi-major axis of target planet & $\atarg$ \\
         Semi-major axis of a planet & $a_p$ \\
         Inner edge of region controlled by target planet & $\atclo$ \\
         Outer edge of region controlled by target planet & $\atchi$ \\
         Transition between small and giant planets & $\atran$ \\
         Semi-major axis of outermost planet & $\aout$ \\
         Maximum distance for bound orbit & $\abound$ \\
         Mass of target planet & $\mtarg$ \\
         Mass of small, inner planets & $\msmall$ \\
         Mass of outermost giant planet & $\mout$ \\
         Radial exponent of giant-planet masses & $c$ \\
         Hill radius of a planet & $R_H$ \\
         Escape velocity of a planet & $\vesc$ \\
         Relative velocity of comet and a planet & $\vrel$ \\
         Keplerian orbital velocity & $\vkep$ \\
         Collision cross section of a planet & $\sigma$ \\
         Probability of planet collision per comet orbit & $\pcol$ \\
         Probability of ejection per comet orbit & $\pej$ \\
         Combined collision and ejection probability & \\
         per orbit & $\prip$ \\
         Area that could contain a planet when a comet & \\
         crosses its orbit & $A$ \\
         New dimensionless distance variable & $y$ \\
         Number of non-absorbing states & $n$
         \end{tabular}
    \caption{List of variables and parameters used in the Markov chain model.}
    \label{table-variables}
\end{table}

The probability of moving between any two states can be described using the transition matrix
\begin{equation}
\begin{pmatrix}
I & O
\\
A & B
\end{pmatrix}
\end{equation}
(see the Appendix of \cite{esposito_1978}, and also \cite{levison_1991}), where
\begin{equation}
I = 
\begin{pmatrix}
1 & 0 & 0 & 0 \\
0 & 1 & 0 & 0\\
0 & 0 & 1 & 0 \\
0 & 0 & 0 & 1
\end{pmatrix}
\end{equation}

\begin{equation}
O =
\begin{pmatrix}
0 & 0 & 0 & 0 & \cdots \\
0 & 0 & 0 & 0 & \cdots \\
0 & 0 & 0 & 0 & \cdots \\
0 & 0 & 0 & 0 & \cdots
\end{pmatrix}
\end{equation}

\begin{equation}
A =
\begin{pmatrix}
0 & 0 & \pcol(1) & \pej(1) \\
\vdots & \vdots & \vdots & \vdots \\
0 & 0 & \pcol(\jtclo-1) & \pej(\jtclo-1) \\
\pcol(\jtclo) & 0 & 0 & \pej(\jtclo) \\
\vdots & \vdots & \vdots & \vdots \\
\pcol(\jtchi) & 0 & 0 & \pej(\jtchi) \\
0 & 0 & \pcol(\jtchi+1) & \pej(\jtchi+1) \\
\vdots & \vdots & \vdots & \vdots \\
0 & F_n & \pcol(n) & \pej(n)
\end{pmatrix}
\end{equation}

  \begin{equation}
B =
\begin{pmatrix}
F_1 & F_1 & 0 & \cdots & 0 & 0 & 0 \\
F_2 & 0 & F_2 & \cdots & 0 & 0 & 0 \\
0 & F_3 & 0 & \cdots & 0 & 0 & 0 \\
0 & 0 & F_4 & \cdots & 0  & 0 & 0 \\
\vdots & \vdots & \vdots & \ddots & \vdots & \vdots \\
0 & 0 & 0 & \cdots & F_{n-1} & 0 & F_{n-1} \\
0 & 0 & 0 & \cdots & 0 & F_n & 0 
\end{pmatrix}
\end{equation}
where $\jtclo$ and $\jtchi$ are the states corresponding to $\atclo$ and $\atchi$ respectively, and
\begin{equation}
F_j = \frac{1-\prip(j)}{2}
\end{equation}

The probability that a comet starting at a distance $a(k)$, will end up in each of the 4 absorbing states is given by the $k$th row of $EA$:
\begin{equation}
P_{k\rightarrow\rm endstate\ i} = (E A)_{ki} 
\label{eq-pendstates}
\end{equation}
where
\begin{equation}
E =
\begin{pmatrix}
1-F_1 & -F_1 & 0 & 0 & \cdots & 0 & 0 \\
-F_2 & 1 & -F_2 & 0 & \cdots & 0 & 0 \\
0  & -F_3 & 1 & -F_3 & \cdots & 0 & 0 \\
0 & 0 & -F_4 & 1 & \cdots & 0 & 0 \\
\vdots & \vdots & \vdots & \vdots & \ddots \\
0 & 0 & 0 & 0 & \cdots & 1 & -F_{n-1} \\
0 & 0 & 0 & 0 & \cdots & -F_n & 1
\end{pmatrix}^{-1}
\end{equation}
To find the probability of a particular endstate, we have to numerically invert the matrix above to get $E$. However, the matrix is tridiagonal, so fast inversion is possible even if $n$ is large \citep{press_1986}.

The expected number of orbits required for a comet initially in state $k$ to reach one of the absorbing states is the sum of the elements in row $k$ of matrix $E$. We can calculate the mean cometary lifetime $\tbar$ by taking the sum of these elements weighted by the orbital period of each state.  Note that this is the mean lifetime for all cometary end states. We have run tests that trace the evolution of individual comets (instead of the ensemble approach presented here),  and these suggest $\tbar$ is also a fair approximation for the mean lifetime of comets hitting the target planet. Orbital periods are longer than average for most comets that are lost by ejection since these tend to be objects that move outwards. However, this effect is largely offset by the fact that comets moving inwards, and hitting the target, tend to survive for many more orbits than comets that are ejected.

We publicly release our framework called \texttt{exoComet} as a \texttt{Python} script on GitHub to allow for easy use and testing (see Discussion section for the link).

\subsection{Comparison with $N$-body Integrations}

As a test of the accuracy of the Markov chain model, we compare predictions made by the scheme with $N$-body integrations of cometary orbits by \cite{marino_2018}. These authors considered a belt of comets located 50 AU from a solar-mass star, and calculated what fraction of these comets evolved onto a periastron distance of 0.5 AU or less. The region $0.5<a<50$ AU was occupied by a series of planets moving on circular, coplanar orbits. The authors examined cases with uniform planet masses, and cases where the planetary mass was a power law of orbital distance. Planetary orbits were spaced apart by a fixed number of Hill radii. For each planetary system, \cite{marino_2018} integrated 20,000 comets for up to 1 Gy.

In order to compare the results of \cite{marino_2018} with the Markov chain model, we replace the target planet with an absorbing inner boundary at 0.5~AU. This change is only made for the purposes of this test. \autoref{tab:comparisonNbody} compares the predictions of the Markov chain model with $N$-body integrations for 5 planetary systems considered by \cite{marino_2018}. While the results differ in detail between the two models, they typically agree to within a factor of a few. Both models predict that ejections ($\fej$) are the dominant end state for all the cases examined. We additionally compare our model with the specific TRAPPIST-1 system in Section \ref{sec:specificsystems} and find results consistent with detailed studies from \citet{kral_2018, raymond_2022}.

\begin{table}[]
    \centering
    \begin{tabular}{c|c||c|c|c||c|c|c|c}
&& \multicolumn{3}{c|}{Marino et al. (2018)} & 
    \multicolumn{3}{|c}{Markov chain} \\
     $\mout$ & $c$ & $\ftarg$ & $\fcol$ & $\fej$ &
    $\ftarg$ & $\fcol$ & $\fej$ & $\tbar$ \\
    \hline \hline
       10 & 0 & .045 & .058 & .897 & .029 & .059 & .881 & 5.2e9 \\
       30 & 0 & .037 & .036 & .927 & .031 & .028 & .941 & 5.8e8 \\
       90 & 0 & .019 & .033 & .948 & .031 & .013 & .956 & 6.4e7 \\
       150 & 1 & .029 & .020 & .951 & .002 & .012 & .985 & 3.9e7 \\
       6 & -1 & .031 & .046 & .923 & .118 & .038 & .819 & 9.8e9
    \end{tabular}
    \caption{Fates of comets in a belt located just outside a multi-planet system calculated using $N$-body integrations or model numbers 7, 1, 6, 2 and 3 respectively from \cite{marino_2018}, and predicted by the Markov chain model. $\ftarg$, $\fcol$ and $\fej$ are the fraction that reach 0.5 AU from the star, collide with a planet, and are ejected from the system, respectively. Here $c$ refers to the radial exponent of giant planet masses.  $\mout$ is expressed in \earthmass, whereas $\tbar$ is in years. }
    \label{tab:comparisonNbody}
\end{table}

\subsection{Example Application}
Here, we describe an example of the Markov chain model. We consider a system with a 5 \earthmass{} target planet at 1 AU, and this is also the innermost planet. There is a region containing small planets, extending out to 3 AU. Giant planets occupy the region between 3 and 30 AU. Each small planet has a mass of 2 \earthmass{} . The giant planet masses follow a power-law in distance, varying from 300 \earthmass{} ($\sim$  $M_{\rm Jupiter}$)  at 3 AU to 15 \earthmass{} ($\sim$ $M_{\rm Neptune}$)  at 30 AU. A belt of comets is located immediately beyond the outermost planet.

\begin{figure}
    \centering
    \includegraphics[width=1.0\linewidth]{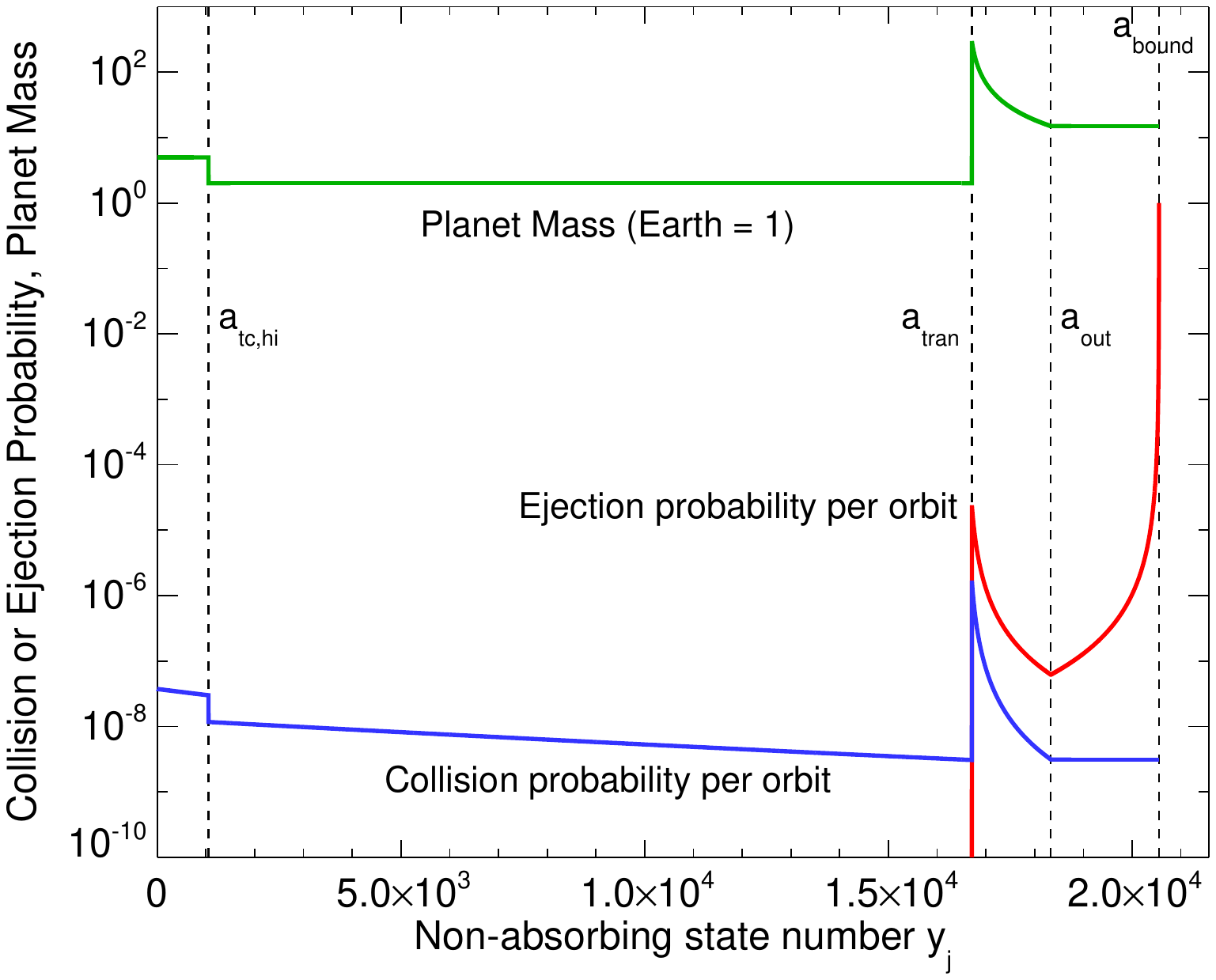}
    \caption{Illustrative example of the Markov chain model showing the probability of planetary collision (blue) and ejection (red), and the mass of the controlling planet (green), for each non-absorbing   state. The y-axis is absolute probability for the blue and red curves, and planet mass (\earthmass) for green.}
    \label{fig:exampleMarkov1}
\end{figure}

In this example, the Markov chain contains about 20000 non-absorbing states representing the different $y$ values for cometary orbits between the target planet and the outermost bound orbit (see Eq.~\ref{eq-yj}). \autoref{fig:exampleMarkov1} shows the masses of planets controlling the dynamics for each state, and also the probability of collision or ejection by a planet during one cometary orbit.

\begin{figure*}
   \centering
   \includegraphics[width=0.48\textwidth]{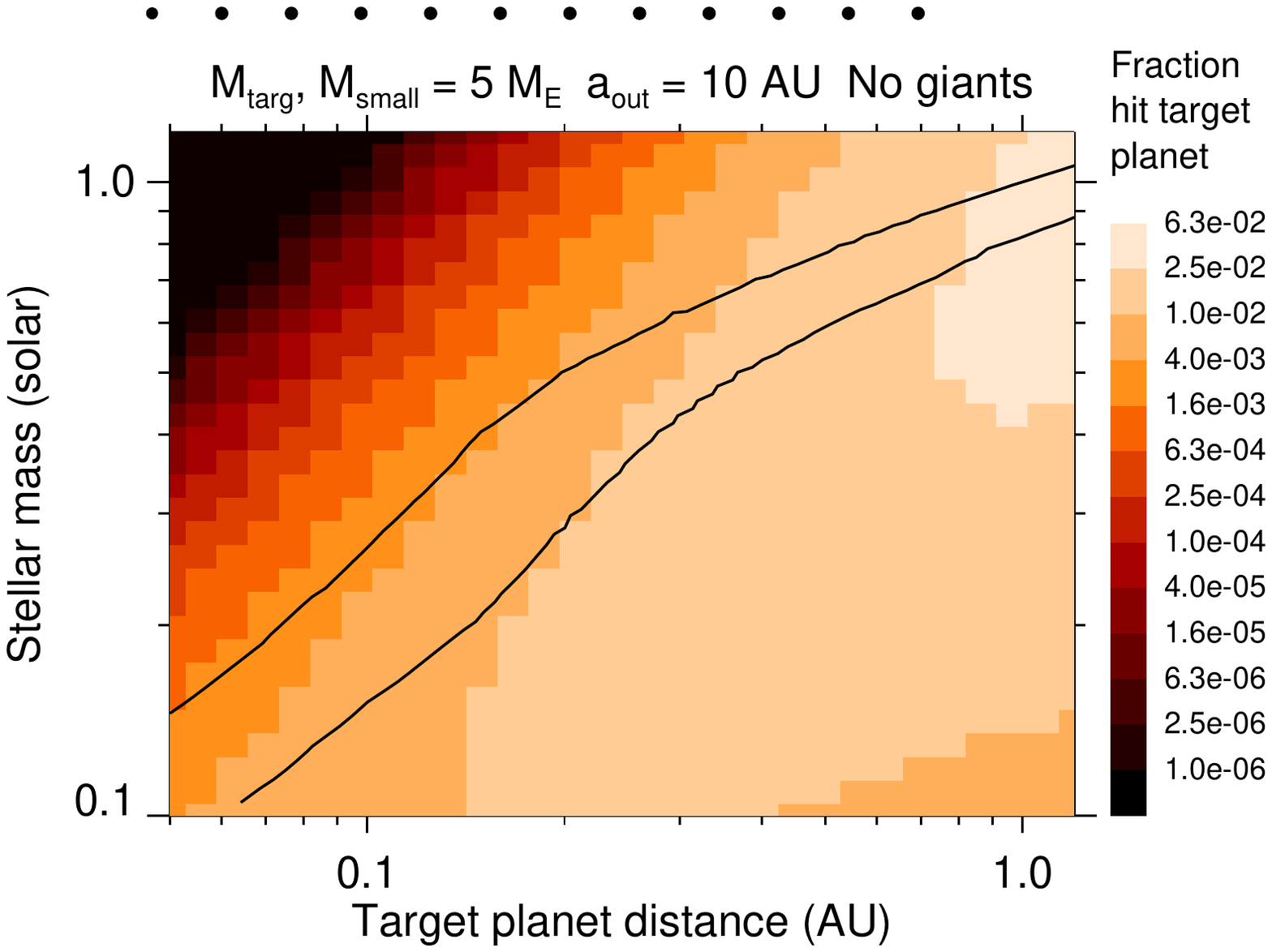}
   \hfill
   \includegraphics[width=0.48\textwidth]{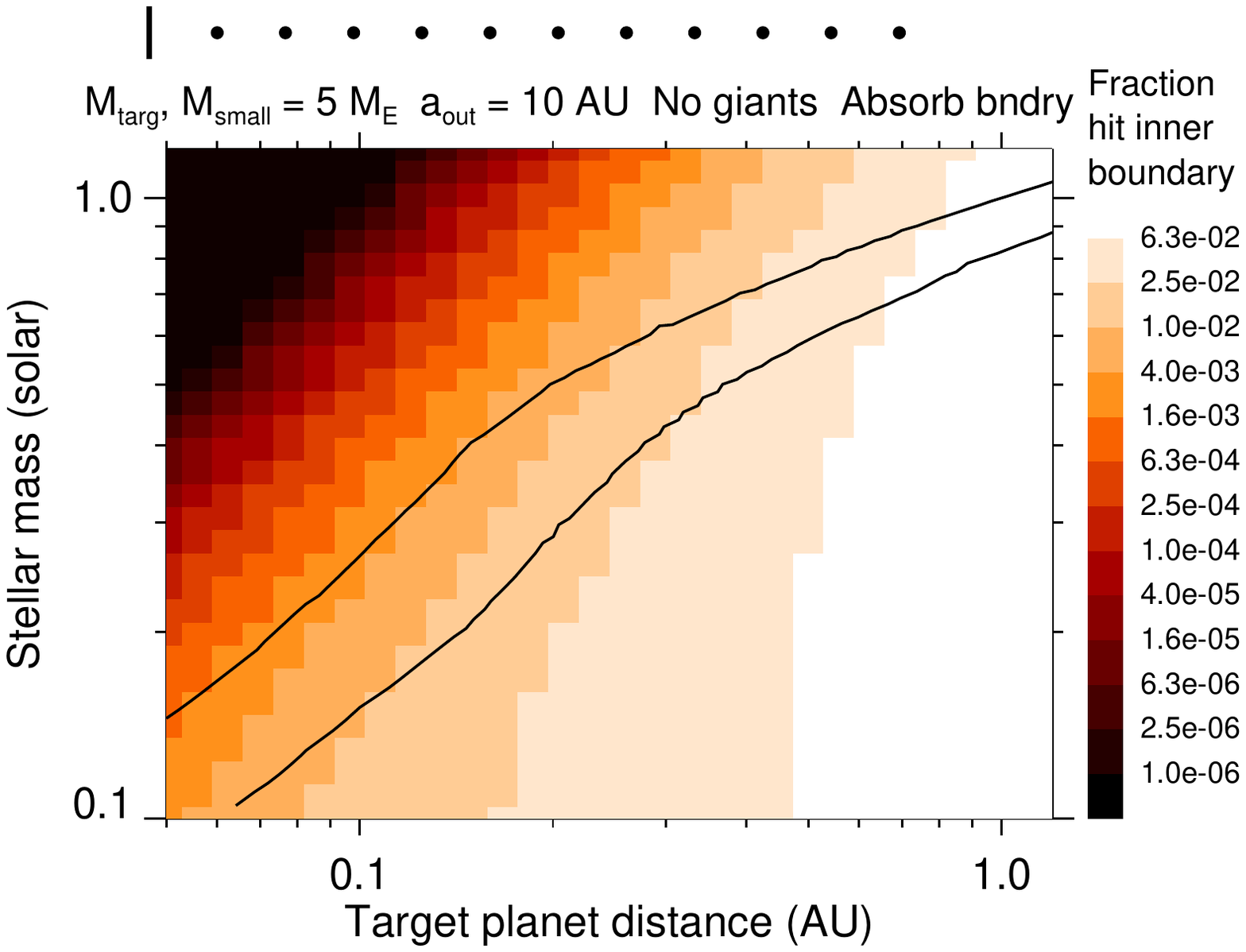}
   \caption{\textbf{Left:} Fraction of comets that collide with a target planet as a function of the stellar mass and the distance of the target from the star. All the planets here have masses of $5 \mearth$, similar to super Earths. The system contains no giant planets. The black curves show the inner and outer edges of the habitable zone \citep{kopparapu_2013}. The row of circles at the top of the figure show a schematic representation of the planetary system. \textbf{Right:} Same as the one on the left, but the target planet is replaced by an absorbing barrier.}
   \label{fig:peapod_nogiants}
\end{figure*}

Using Equation \ref{eq-pendstates}, the fraction of comets that will hit the target planet is about 0.1\%. Approximately 4\% of the comets will collide with one of the other planets. The remaining 96\% will be ejected or diffuse to the outer edge of the grid and become unbound.

Comets begin in the state corresponding to a distance $\aout$. The ejection probabilities in the outer region are quite high due to the larger planetary masses and lower stellar gravitational potential well. 
The large number of states inside $\atran$ is the result of the small mass of the planets in this region. These planets lack sufficient mass (i.e., $\vesc / \vkep < 1$) to cause ejection, although collisions are possible. (Equivalently, the planets have a small Safronov number \citep{torres_2008}). The inner planets scatter comets very weakly, so it takes many orbits for comets to diffuse across this region, allowing a significant fraction to diffuse outwards again before they can reach the target.

\begin{figure*}
   \centering
   \includegraphics[width=0.32\textwidth]{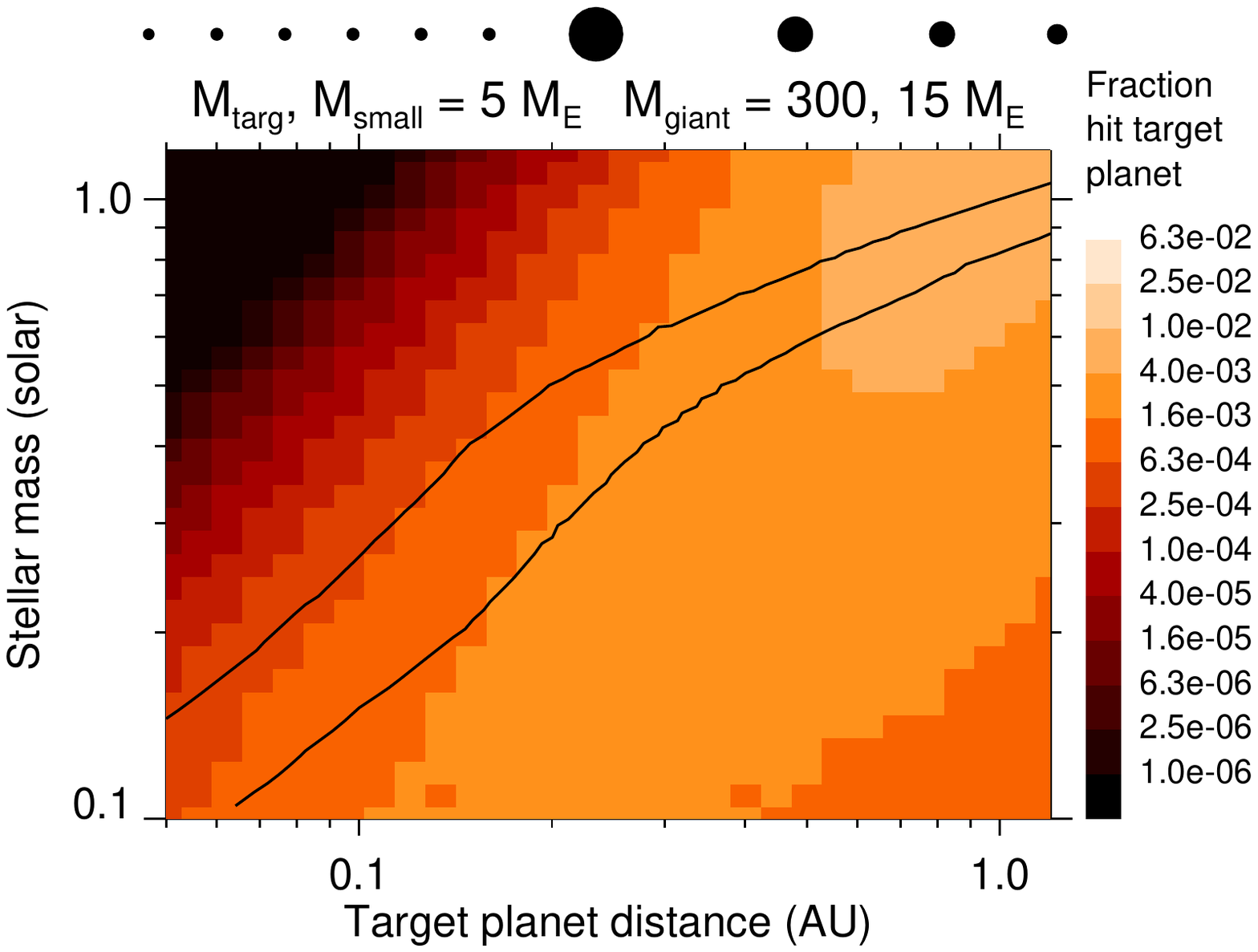}
   \hfill
   \includegraphics[width=0.32\textwidth]{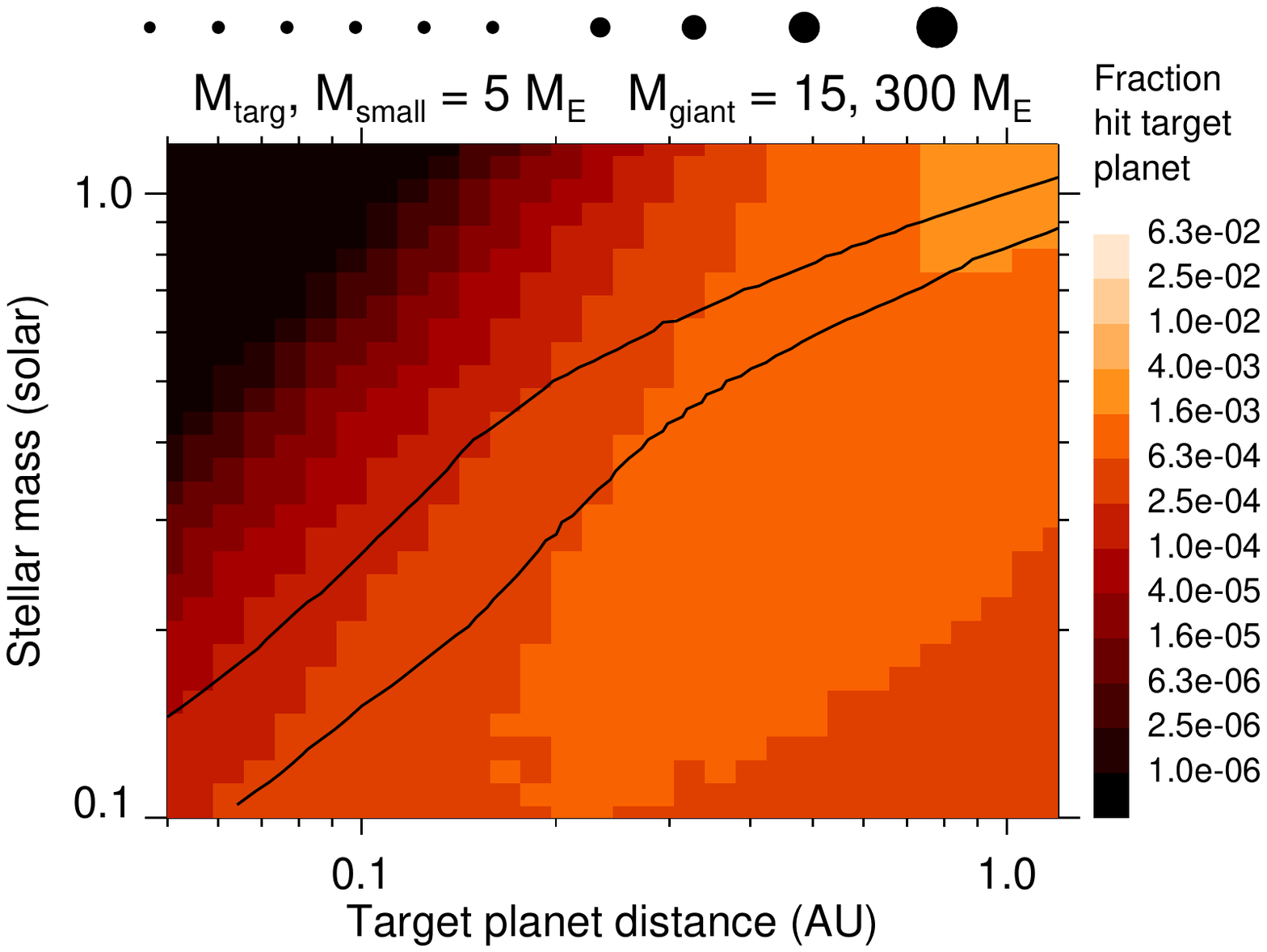}
   \hfill
   \includegraphics[width=0.32\textwidth]{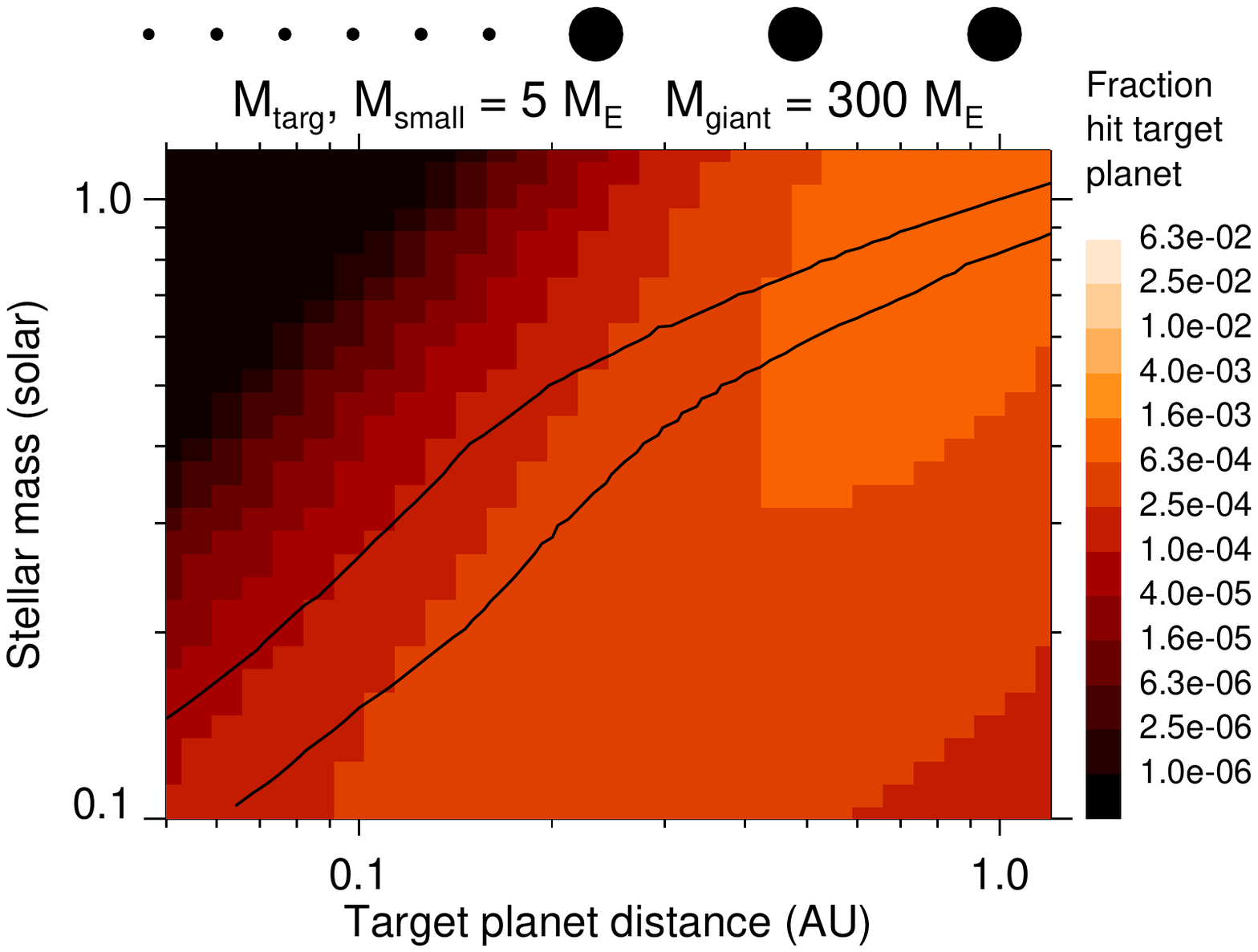}   
   \caption{Similar to \autoref{fig:peapod_nogiants}, but now with giant planets in the outer system to show their impact on the resultant comet fraction that collides with the target planet. In each case, the outer planet is at 10 AU. \textbf{Left:}  The region beyond 1.5 AU contains giant planets with masses decreasing from 300 to  $15~\mearth$. \textbf{Middle:}  The region beyond 1.5 AU contains giant planets with masses increasing from 15 to  $300~\mearth$. \textbf{Right:} The region beyond 1.5 AU contains giant planets with masses of $300~\mearth$. }
   \label{fig:peapod_wgiants}
\end{figure*}

%
%
\section{Delivery of Comets to the Habitable Zone}\label{sec:HZdelivery}

\subsection{Without outer giant planets}

In this Section, we focus on the effect of three of the most important factors that determine the delivery of comets to the target planet: the mass of the star, the distance of the target planet from the star, and the giant planets in the system. 

To illustrate the effect of these factors, we utilize the `\textit{peas-in-a-pod}' archetypical Kepler system of uniformly spaced super-Earth planets \citep{weiss_2018}, but extending out to the outer system. \autoref{fig:peapod_nogiants} (left) shows the fraction of comets that hit a target planet for a grid of systems with different stellar masses and target planet distances. The target planet and all the other planets have a mass of $5~M_\oplus$, and the outermost planet is 10 AU from the star. Here there is no $\atran$ where the planets switch from small inner planets to outer giant planets, since there are no giant planets in these systems. The black curves in the figure show the inner and outer edges of the star's habitable zone \citep[Fig. 7 from][]{kopparapu_2013}.

For target planets that are closer to the star than about 0.5 AU, the collision probability falls rapidly with decreasing target distance $\atarg$ and increasing stellar mass $\mstar$. When $\mstar$ is large or $\atarg$ is small, it takes many steps for a comet to reach the target, increasing the likelihood that the comet will be ejected or collide with another planet before it reaches the target.

For target planets beyond about 0.5 AU, the fraction of comets that hit the target is much less sensitive to the stellar mass, and can actually increase with stellar mass in some cases. 

The explanation for this behaviour becomes clearer if we replace the target planet with an absorbing barrier, as shown in \autoref{fig:peapod_nogiants} (right). Now, the fraction of comets reaching the barrier does not increase with stellar mass at large $\atarg$.

Returning to \autoref{fig:peapod_nogiants} (left), when $\atarg$ is large, some comets reach the distance of the target planet but they are scattered outwards again before they can hit the target. Many of these comets are subsequently lost by ejection or collision with a different planet.

\subsection{With outer giant planets}

\autoref{fig:peapod_wgiants} shows cases similar to \autoref{fig:peapod_nogiants} for systems that include giant planets.  In the simulations discussed in this section, $\atran$ or the transition between inner and outer planets is at 1.5 AU and the outermost planet is always at 10 AU. In the first panel of the figure, the giants have masses that decrease from $300~\mearth$ ($\sim$ $M_J$) at 1.5 AU to $15 \mearth$ at 10 AU. In the second panel, the giant-planet trend is reversed, with masses increasing with distance. In the last panel, the giant planets all have masses of $300 \mearth$. In all of these cases, the fraction of comets hitting the target planet behaves in a similar way to \autoref{fig:peapod_nogiants}. However, the maximum collision probability declines by a factor of a few compared to the previous case. Delivery of comets to an inner planet  is most efficient when no giant planets are present, but when giant planets \textit{are} present, a Solar system-like configuration with giant planet masses decreasing with distance is more effective for the delivery of comets.

\begin{figure*}
   \centering
   \includegraphics[width=0.48\textwidth]{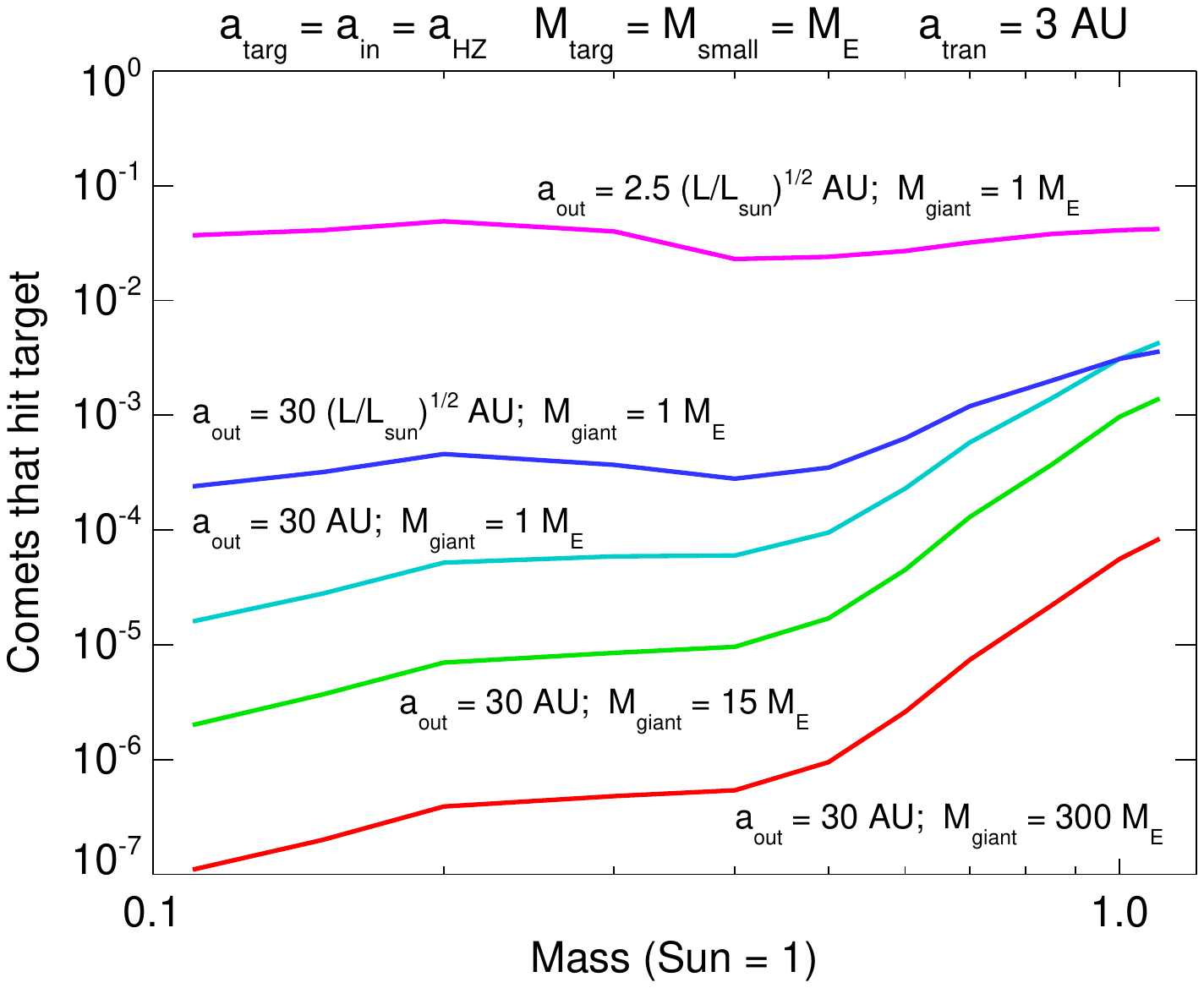}
   \hfill
   \includegraphics[width=0.48\textwidth]{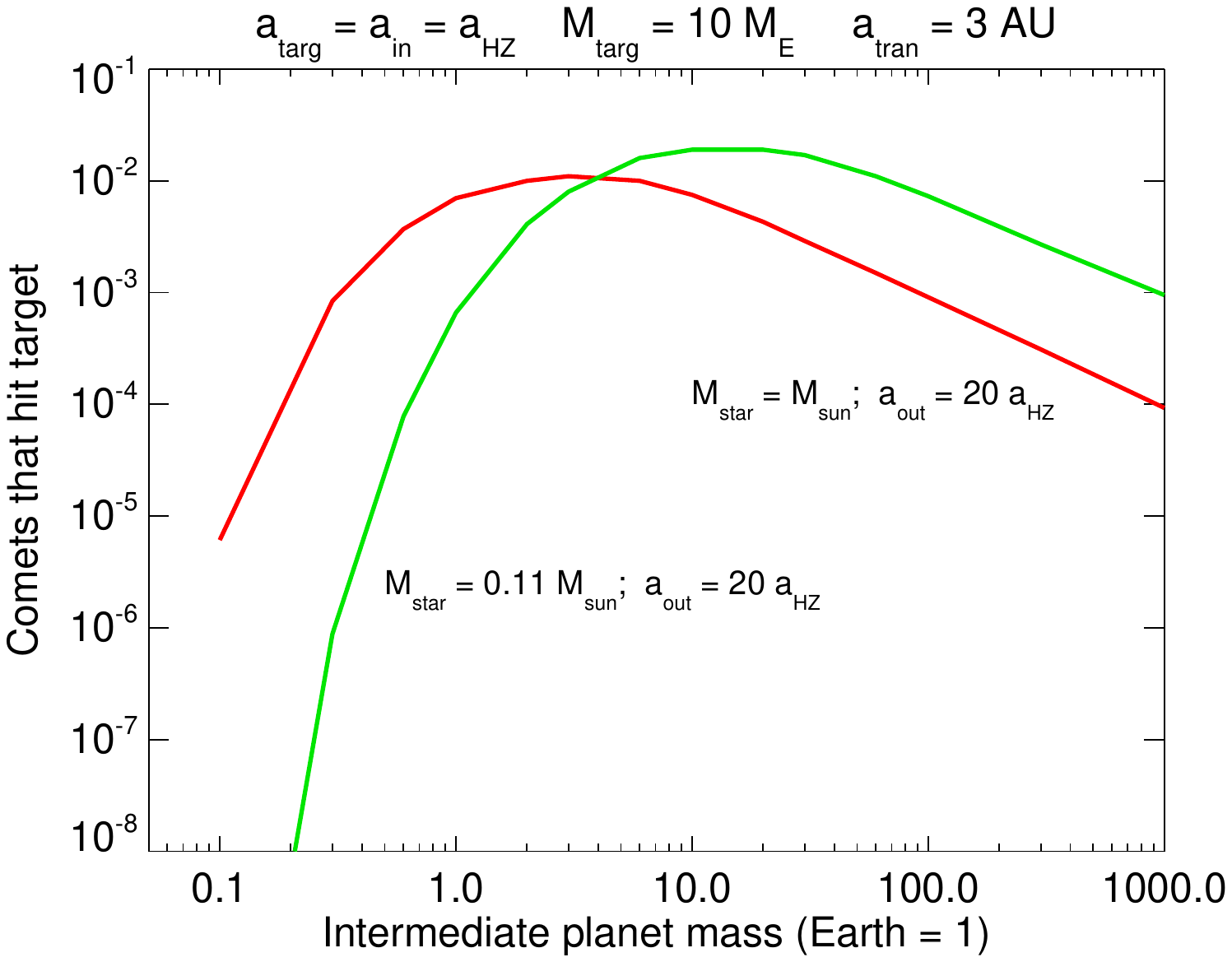}
   \includegraphics[width=0.48\textwidth]{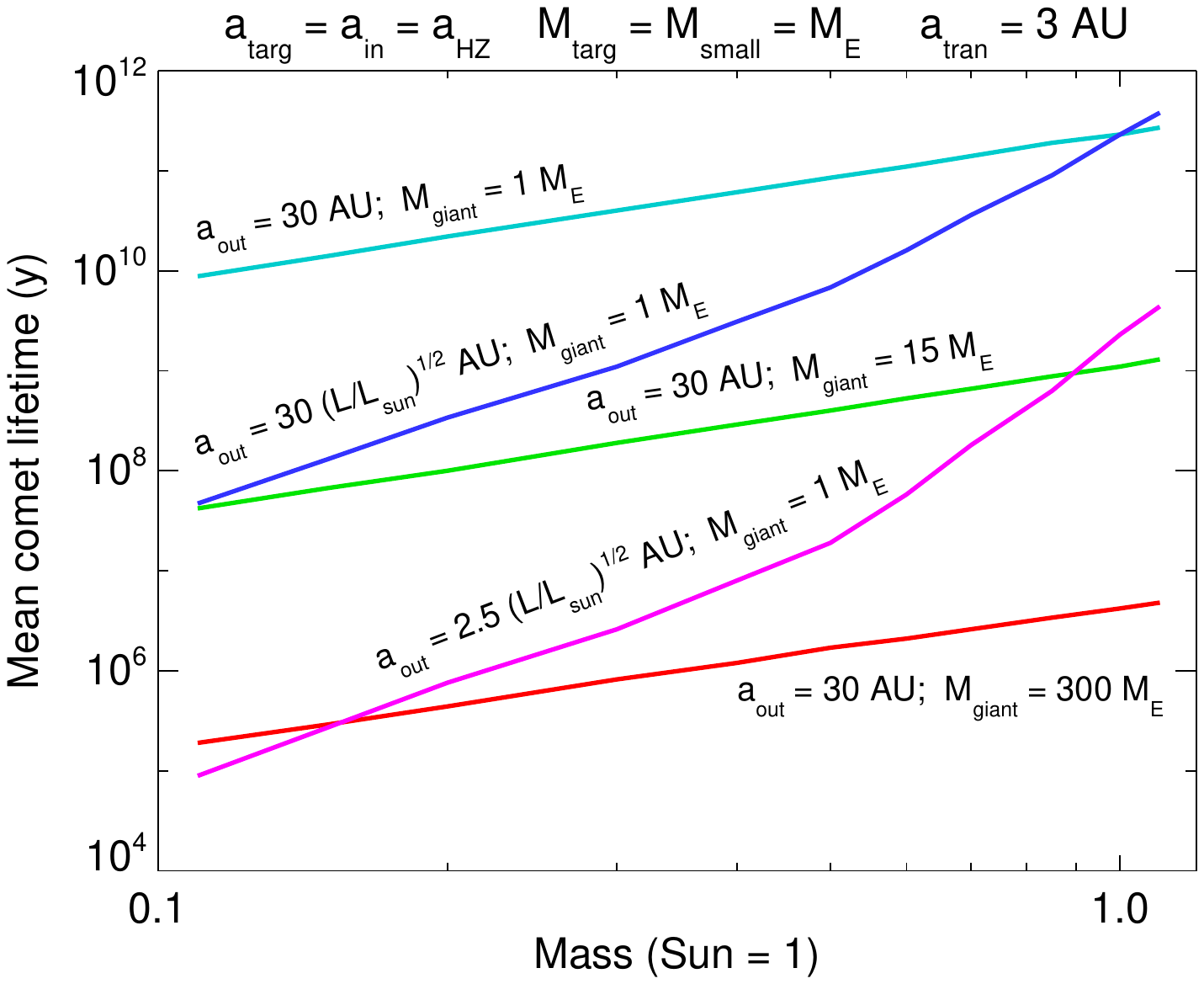}
   \hfill
   \includegraphics[width=0.48\textwidth]{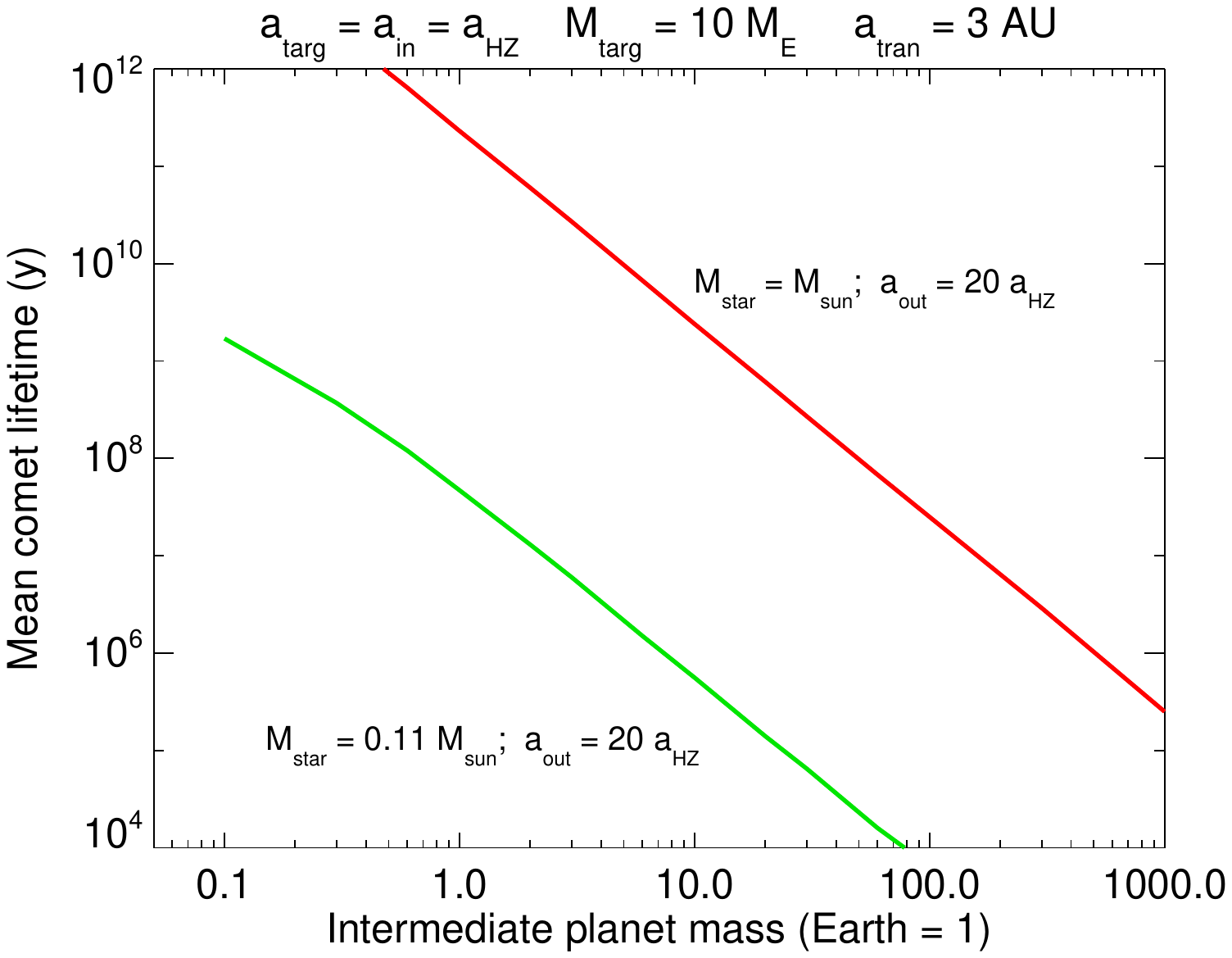}
   \caption{We probe the effect of different outer planet configurations here, where the top row shows the comet fraction that hit the target, and the bottom row shows the mean comet lifetime. \textbf{Left:} We show the fraction of comets that collide with a 1 $\mearth$ planet in the middle of the habitable zone as a function of stellar mass, with a transition ($\atran$) between the inner and outer systems at 3 AU. The red, green and cyan lines depict scenarios with 300 $\mearth$, 15 $\mearth$, and 1 $\mearth$ outer planets from $\atran$ to $\aout$. In navy blue we show a similar configuration with 1 \earthmass{} planets throughout, but now where the hypothetical exo-Kuiper belt ($\aout$) is not fixed at 30 AU, but its distance scales with the square root of the stellar luminosity so that the temperature here is fixed). Lastly, pink shows a different scenario where instead of comets from the exo-Kuiper belt we show the approximate equivalent when the system ice line is the source of material.  \textbf{Right:} The effect of changing the outer planet mass for a 1 \solmass{} star and 0.11 \solmass{} late M-dwarf, now assuming a 10 \earthmass{} target planet, with the habitable zone (HZ) and location of the exo-Kuiper belt ($\aout$) \textit{scaling with stellar luminosity}. \textbf{Takeaway:} The fractional delivery of cometary material from the outer stellar system to a hypothetical planet in the habitable zone depends on the relative target and outer planet masses, and is generally favoured in more compact planetary systems (regardless of host stellar mass; comparing pink vs blue vs cyan line in the left column).}
   \label{fig:SummaryWaterDelivery}
\end{figure*}

To succinctly illustrate the effect of host stellar mass and system architecture (including giant planet mass) on the fraction of comets that hit the target planet, we include \autoref{fig:SummaryWaterDelivery} and summarize the effects here:

\begin{enumerate}
    \item The delivery of cometary material from the outer stellar system to a hypothetical 1 \earthmass\ planet in the habitable zone is substantially controlled by the outer planets, which scatter material inwards and outwards, with higher planet masses increasingly favouring ejection due to a close encounter.
    \item The stellar mass dependence of this fraction is largely related to the physical scaling of the system. If M-dwarf exoplanetary systems (with respect to Kuiper belt and ice line locations) scale down in size commensurate with the stellar luminosity, then the stellar dependence of this fraction mostly vanishes (assuming similar planetary architectures, Figure 5 right). In other words, the compactness of a hypothetical M-dwarf planetary system should make up for the lower stellar mass as far as the inward delivery of volatiles by comets is concerned.
    \item To a first approximation, the planet-to-star mass ratio determines the magnitude of the change in a comet's orbit per revolution as it diffuses due to planetary perturbations (see Equation \ref{eq-deltaa}). The mean cometary lifetime varies with the square of the number of steps required to reach an end state, since the evolution is a random walk. This explains why the red, green and cyan curves in the lower left panel are spaced apart by roughly two orders of magnitude. The mean cometary lifetimes in the lower right panel, for the two values of the stellar mass, differ by an additional two orders of magnitude because the size of the system is scaled by the size of the HZ (which scales roughly with the stellar luminosity.
\end{enumerate}

%
%
\section{Solar System and Re-scaled Exosystems}\label{sec:specificsystems}

\begin{figure*}
    \centering
    \includegraphics[width=0.6\textwidth]{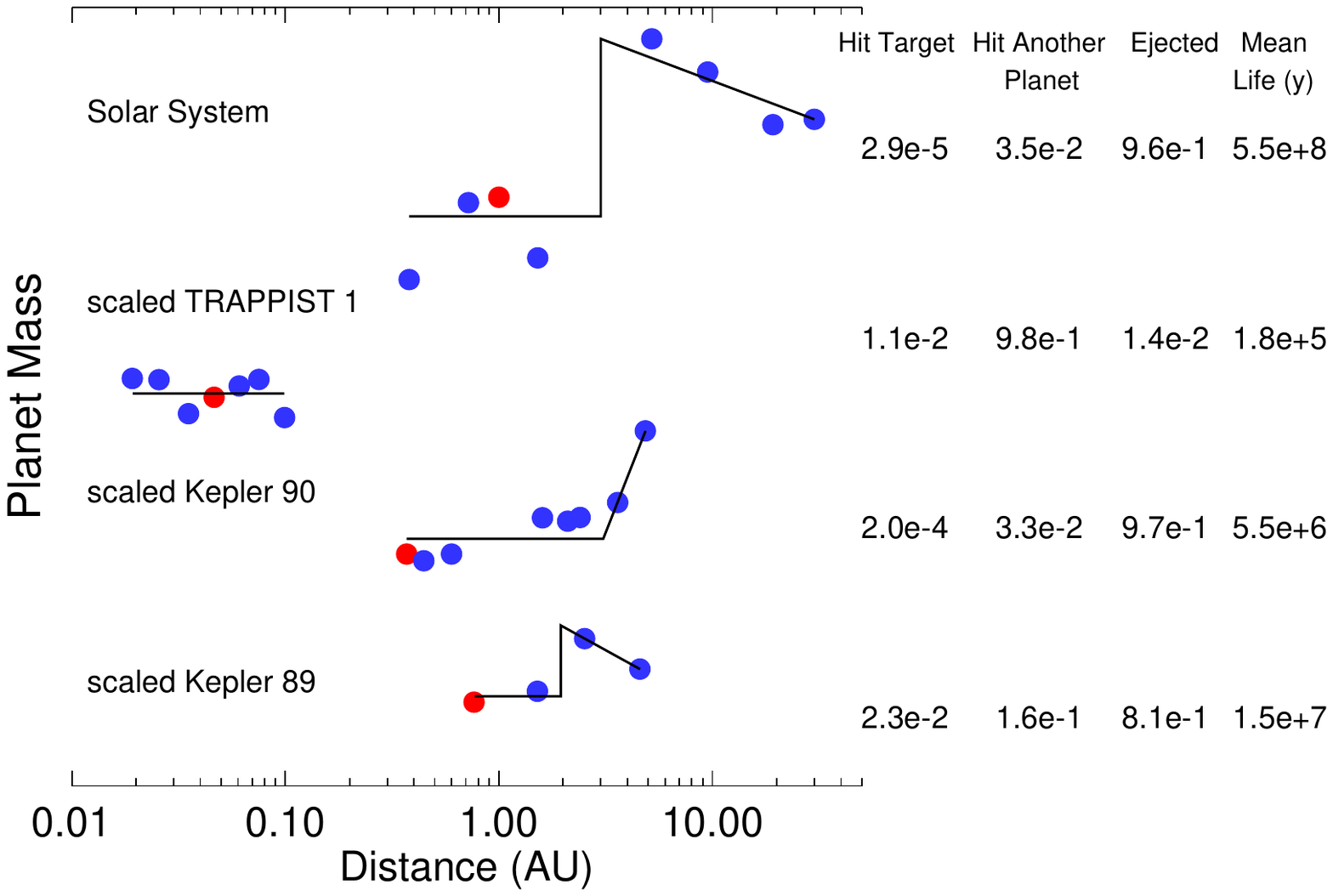}
    \caption{Illustrative example of specific multi-planet systems to show the impact of system configurations and masses on the probability of cometary impact and ejection. This also serves as an example application of this framework. The solid black line depicts the adopted planetary mass function, whereas the dots are the actual planet masses at their actual semi-major axes (unless otherwise specified). The numbers in the columns on the right are fractions of comets that hit the target, other planets in the system, or get ejected; as well as the mean cometary lifetime.}
    \label{fig:scaledExosystems}
\end{figure*}

In this Section we demonstrate some example applications of this framework to specific planetary systems to further investigate the  effect of different planetary and system configurations on cometary delivery (of typically volatiles) from outer exoplanetary systems. The left column of \autoref{fig:scaledExosystems} illustrates how we set up the masses of the small planets and giant planets (black solid line) so that these trends broadly follow the real masses of the system's planets (blue), with the target planet in red. The numbers on the right of \autoref{fig:scaledExosystems} represent the fraction of comets starting just outside the outermost planet that collide with the target planet. The fraction of comets that hit other planets, the fraction that are ejected from the system, and the mean cometary lifetime are also shown. 

\subsection{Solar system}
We begin with the Solar System (top row of \autoref{fig:scaledExosystems}), examining the delivery of comets from the Kuiper belt to Earth. The great majority of comets are ejected, and only a tiny fraction reach the target. This is due to the large number of steps required to cross the terrestrial-planet region, and the large orbital distances of the giant planets, which leads to a high probability of ejection by these planets. We convert the fractional delivery efficiencies from \autoref{fig:scaledExosystems} into absolute masses assuming a reservoir mass. If we adopt the present day Kuiper belt mass of $\sim$ $10^{-2}$ \earthmass{} \citep[][]{pitjeva_2018}, the total mass delivered by this cometary mechanism to the Earth should be roughly $10^{-7}$ \earthmass{}. However we emphasize that this is a conservative floor. Solar system formation and accretion models require a Kuiper belt that was at least $\sim$ 10 \earthmass{} \citep{stern_1996, kenyon_1998, nesvorny_2018}, which would provide a total mass delivery based on our model of $\sim$ $10^{-4}$ \earthmass{}  (compared to $\sim 2\times 10^{-4} M_\oplus$ for Earth's oceans today\footnote{See \cite{joiret_2024} for a detailed study of different sources for Earth's volatile budget}.). Furthermore, the mean cometary lifetime that we derive for the Solar system case $\tbar$ $\sim 0.55$ Gyr would suggest that this delivery is not steady state during the lifetime of the Solar system but dominated by the early epoch when the Kuiper belt was much more massive.  

Strictly speaking, our model only gives the timescale for comets to reach Earth for comets with orbits that initially cross Neptune. This region has already been largely emptied in the modern Kuiper belt. Most of the bodies currently colliding with Earth had to evolve from their primordial orbits in order to become Neptune crossing, at which point our model becomes valid. Depending on the dynamical pathway required to become a Neptune crosser, the Markov chain model can significantly underestimate the time required for Kuiper-belt objects to reach Earth.

\subsection{TRAPPIST-1}
The second row of \autoref{fig:scaledExosystems} shows a version of the TRAPPIST-1 system that has been rescaled so that the planetary orbital distances are increased by a factor of 1.6. We increased these distances so that there is a reasonable chance that small bodies originating \textit{just} beyond the outer planet are cold enough to have an icy composition.  Interestingly we find that in a compact system like TRAPPIST-1 with only low-mass planets, the majority of the exo-comets tend to hit one of the planets, with $\sim$ 1\% of the cometary flux colliding with the target planet --- TRAPPIST-1e. If we speculate on the existence of an exo-Kuiper belt around TRAPPIST-1, and assume that it is 10\% the mass of our primordial Kuiper belt to roughly scale linearly with stellar mass ($\sim$ 10\% of 10 \earthmass{ $\sim$ 1 \earthmass{}}), then the total mass delivered through this mechanism to TRAPPIST-1e over the system age should be $10^{-2}$ \earthmass. We note that this is likely an over-estimation for TRAPPIST-1 given the scaled up version assumed here, and hence we also ran a simulation based on the original, unscaled TRAPPIST-1 system. Here, the planetary masses are the same as those in \autoref{fig:scaledExosystems}, while the distances are a factor of 1.6 smaller. In this case, the fraction of comets hitting the target planet was reduced by roughly an order of magnitude, and as before the majority of comets collided with one of the other planets.

Our estimate for the scaled TRAPPIST-1 (second row from \autoref{fig:scaledExosystems}) is on the upper end of the independent upper limit of $10^{-4}$ -- $10^{-2}$ \earthmass{} of late accretion derived for TRAPPIST-1 for each planet post gaseous disk dispersal by \citet{raymond_2022}. We can also compare this with estimates for TRAPPIST-1 from \citet{kral_2018} who include the Kozai-Lidov mechanism and Galactic-tide delivery channels alongside planet scattering in their modelling. They suggest that given collisional lifetime estimates, the compact belt we have assumed here for TRAPPIST-1 is unlikely to exist. They estimate the inward scattering of comets from an outer belt by invoking additional hitherto undiscovered planet/s, and find that of the comets that make it to the inner system (akin to the 0.1 AU we start at here),  $10^{-2}$ can get accreted on to the planets, which is similar to the $\sim 1\%$ we report in \autoref{fig:scaledExosystems}.

We also give the mean cometary lifetime $\tbar$ in the rightmost column of the figure. This helps diagnose whether the delivery is prompt or more steady state over the system lifetime. For TRAPPIST-1 our estimate is $<$ 1 Myr. The long pre-main sequence lifetimes of M-dwarfs can last $\sim 10^{8}$ -- $10^{9}$ years \citep{laughlin_1997}, during which the rocky planets might experience atmospheric loss due to the high-energy radiation from the host star \citep{luger_2015, tian_2015}. Thus if volatiles from exocomets are delivered to TRAPPIST-1 like systems in $<$ 1 Myr as we suggest here, they would also be vulnerable to the same processes that strip away the primordial inventory and cannot meaningfully replenish the system. We therefore suggest that the $\tbar$ calculated here relative to the pre-main sequence lifetime (particularly for M-dwarfs) is an important metric to consider delivery efficiency and volatile survivability.

\subsection{Kepler 89 and Kepler 90}
We consider two compact multi-planet systems, based on (i) Kepler 90  with seven (potentially eight) planets, where the inner ones are low mass with an outer giant planet \citep{cabrera_2014}, (ii) and Kepler 89 with four planets \citep{weiss_2013}. In both cases, we have rescaled the orbital distances of the planets, increasing the semi-major axes by factors of 5 and 15 for Kepler 90 and 89, respectively. This was done to place the outermost planet near the ice line for the star so that a belt of minor bodies just beyond this planet would contain icy material.

The fraction of comets predicted to hit the target planet differs by roughly two orders of magnitude for the two cases. It is $\sim 2\times 10^{-4}$ for the scaled Kepler 90 system, and $\sim 2\times 10^{-2}$ for the scaled Kepler 89 system. The behaviour for the scaled Kepler 90 like system resembles that for the Solar System case, with the great majority of comets being ejected, while a few percent hit non-target planets, and a tiny fraction reach the target. The cometary delivery efficiency for the scaled Kepler 89 case is somewhat similar to that for the scaled TRAPPIST-1 system, although the dominant fates for the comets are different (ejection versus collision with another planet, respectively.

There are two plausible reasons why fewer comets reach the target planet in the scaled Kepler 90 system than the scaled Kepler 89 case: (1) Having giant planets with masses that decrease with distance (like Kepler 89) allows more comets to hit the target planet because the number of steps needed to diffuse to large distances (leading to ejection) increases when the outermost planets are less massive. Conversely, the number of steps needed to reach the target gets larger when the inner giant planets are less massive (like Kepler 90), which favours ejection over collision with the target planet. (2) The target planet in the scaled Kepler 90 system is twice as close to its star, so that more steps are required to reach it, lowering the chance that a comet will collide with this planet before another fate occurs.

We test this interpretation by making two changes to the scaled Kepler 90 system: (1) we swap the masses of the two outermost planets, thereby reversing the mass trend for the giant-planet region, and (2) we move the target planet distance to be similar to that for the scaled Kepler 89 system. After making these changes, we find that the fraction of comets hitting the target is $1.7\times 10^{-2}$, which is almost the same as the fraction for the scaled Kepler 89 system.

For reference, we also ran cases in which the Kepler 89 and Kepler 90 systems were not rescaled so that their original size was preserved. This led to a large decrease in the fraction of comets that collided with the target planet in each case: $2\times 10^{-5}$ and $2\times 10^{-10}$ for Kepler 89 and 90 respectively. For Kepler 90, most of the comets were ejected, as in the rescaled system. However, for the unscaled Kepler 89 case, the main fate was collision with a non-target planet rather than ejection.

%
%
\section{Discussion \& Conclusion}

In this work we have developed a general numerical framework to quantify the delivery of material (presumably volatiles) from outer planetary systems through comet-like objects in their exo-Kuiper belts to inner systems. Gravitational interactions with planets in these multi-planetary systems are expected to shepherd the comets inwards towards the host-star, or cause collisions with the planet, or eject them. Dividing the planetary system into multiple interacting states, we quantify the probabilities of the comet moving between successive states as a matrix, which we then invert numerically. This framework is extremely fast and generalizable compared to \textit{N}-body simulations, but does have its limitations. We describe the formalism, including its limitations, and comparison with \textit{N}-body simulations in Section \ref{sec:methods}, and also make the code publicly available\footnote{\url{https://github.com/shbhuk/exoComet}, and archive a static version at \url{https://zenodo.org/records/24323636}.}.

We then apply this to a specific science case exploring the impact of system architecture (planetary masses, semi-major axes, and stellar mass) on the fraction of comets that get delivered from exo-Kuiper belts to their system habitable-zone in Section \ref{sec:HZdelivery}. We find that the fractional delivery of comets is is most efficient with a chain of small planets (though we caution that the effects of orbital resonances are not considered here), with more massive planets typically resulting in ejection. This is consistent with previous $N$-body studies from \cite{marino_2018} and \cite{wyatt_2017}. 

We also find a host stellar mass dependence for this cometary fraction if planetary systems across 0.1 -- 1 \solmass{} had transitions between inner and outer systems (typically at the ice line), as well as the exo-Kuiper belt at similar distances from their host stars, i.e., not stellar mass dependent. Conversely, if we assume a more physical and observationally supported orbital distribution of planets, where the habitable zones $a_{HZ}$, the small-planet to giant-planet transition $\atran$, and the exo-Kuiper belt location $\aout$ all scale with stellar luminosity --- thereby resulting in more compact planetary systems around low mass stars --- we find that the fractional delivery of comets is largely independent of the host star mass. 

Next, we apply this framework to a few specific systems such as the solar system, TRAPPIST-1, Kepler 90 and Kepler 89 in Section \ref{sec:specificsystems}, and find results comparable with previous studies for TRAPPIST-1. We note the importance of considering the timescale for delivery of volatiles relative to the pre-main sequence lifetime (particularly for M-dwarfs), while assessing volatile inventories.

We also emphasize that despite its limitations the computational and algorithmic simplicity of this framework allow it to be used for parameter space exploration (as demonstrated here), and also to be coupled with Monte-Carlo models trying to incorporate observational uncertainties into calculations. Finally, this framework can also be coupled with population syntheses estimates to add another layer to models that already quantify the impact of initial conditions and assumptions on the formation and evolution of planets, and allow for these to be further propagated to the delivery of comets and volatile material to their inner systems. This is currently not feasible for $N$-body methods at comparable coverage of parameter space.

For giant planets, post-formation enrichment of planetary atmospheres through cometary pollution could potentially be detectable \citep{sainsbury-martinez_2024} similar to the collision of comet Shoemaker-Levy 9 for Jupiter in 1994 \citep{levy_1998, flagg_2016}. Similarly for smaller rocky planets, impactors could produce a secondary atmosphere that could be detectable with JWST and the upcoming Extremely Large Telescopes (ELTs). Our model could be used to make predictions for the delivery rate in different exoplanet systems. However, we caution that given the observational biases with our planetary detection techniques, the outer planetary systems ($>$ 1 AU) that are responsible for  controlling the inward flux of comets are poorly constrained in terms of planetary occurrence and architecture. Given the computational efficiency of our model, these uncertainties could be accurately propagated to volatile delivery predictions through Monte-Carlo methods or Bayesian marginalization.

Luckily these constraints are likely to improve within the next few years, when astrometry time series from Gaia DR4 and DR5 \citep{sozzetti_2014, perryman_2014, lammers_2026} will contribute to 1000s of exoplanets, alongside microlensing detections of the recently launched Roman Space Telescope  \citep{penny_2019}. This treasure trove of observations within the next decade will provide unprecedented constraints on the architecture and demographics of outer exoplanetary system, which can then be coupled with our formalism to identify systems favourable for volatile delivery and subsequent observations with the ELTs and potentially the Habitable Worlds Observatory. 

Surveys of debris disks around FGK stars with \textit{Spitzer} and \textit{Herschel} suggest that our Kuiper belt is somewhat typical, perhaps even on the lower mass end of the typical debris disk studied \citep{montesinos_2016, sibthorpe_2018}. Though this is driven by a limited sample size, future far-infrared missions --- such as the proposed PRobe for-Infrared Mission for Astrophysics \citep[PRIMA;][]{moullet_2023} mission --- would build upon these and provide stronger constraints on the typical mass of exo-Kuiper belts as well as their correlations with stellar properties. Debris disk constraints can then be coupled with fast and flexible frameworks such as the one developed here to not just study volatile debris but potentially also the frequency of collisions, such as Earth's moon forming impact \citep{cameron_1976, canup_2001}. 

\section{Acknowledgements}

We thank the anonymous referee for a careful and constructive review that improved the clarity and quality of this manuscript.

We thank  Conel M. O’D. Alexander, Ravit Helled, Johanna Teske, Julien Rojas and Alycia Weinberger for their detailed read of the manuscript and insightful comments that helped improve this work.

SK acknowledges the use of Claude AI to convert the dynamical model code from Fortran90 to Python, which was subsequently spot checked with multiple examples.

\bibliography{exocomets_v2}{}
\bibliographystyle{aasjournalv7.1}

\end{document}